\documentclass[twocolumn]{aastex63}
\usepackage{natbib, bm, graphicx}

\shorttitle{Rapid solidification of the mushy magma ocean retains water}

\shortauthors{Miyazaki}

\begin{document}
\title{Rapid solidification of the mushy magma ocean traps water in the mantle and suppresses chemical fractionation}

\correspondingauthor{Yoshinori Miyazaki}
\email{yoshi.miyazaki@rutgers.edu}

\author[0000-0001-8325-8549]{Yoshinori Miyazaki}
\affil{Department of Earth and Planetary Sciences, Rutgers University\\
Piscataway, NJ 08854 USA}

\begin{abstract}
The solidification of a magma ocean often marks the final stage of planetary accretion, during which volatiles may outgas and the mantle chemically fractionate. In this study, a 1-D thermochemical model of a coupled atmosphere-magma ocean system is presented, with Gibbs energy minimization self-consistently providing the melt fraction, superadiabaticity, and melt-solid density contrast at every time step. The results highlight gravitational instability within the growing mushy layer as the leading heat transport mechanism, which solidifies the mantle faster than residual melt can percolate out, while vigorous mixing erases the compositional fractionation caused by melt transport. Water thus remains trapped in the interior rather than degassing, weakening the greenhouse effect and sustaining the rapid cooling that caused the trapping, forming a positive feedback. This implies a thin basal magma ocean and a water-poor surface after solidification, setting the initial conditions for subsequent planetary evolution.
\end{abstract}

\section{Introduction}
% Importance of water
Liquid water is crucial for the metabolism of terrestrial organisms, and its presence on a planetary surface is considered a fundamental prerequisite for the emergence of life. As the search for extraterrestrial life intensifies, so does the importance of understanding how water becomes available within the hydrosphere of rocky planets \citep{Miyazaki2022b, Thames2026}. The availability of liquid water has typically been discussed from two perspectives: the delivery of water to a planet \citep[e.g.,][]{Morbidelli2000, OBrien2018} and the stability of liquid water on a surface \citep[e.g.,][]{Kopparapu2013, Kodama2019}. Even when terrestrial planets acquire ample amount of water, however, a substantial amount of it may be sequestered within the planetary interior, limiting its availability on surface \citep{Hier-Majumder2017, Miyazaki2022b}. Water partitioning to the hydrosphere is thus likely a critical, but not guaranteed, step toward establishing surface oceans on planetary surface. 

% Magma ocean stage determines the interior water amount
One of the most consequential stages for volatile redistribution is the magma ocean phase. Giant impacts, including the Moon-forming event, are considered to be common during planetary formation \citep{Quintana2016}, creating a large scale mantle melting during the formation of planets. Rapid convection of a magma ocean allows for efficient ingassing of volatiles, potentially sequestering a large amount of volatiles, especially water, in the interior \citep{Salvador2023a}. This study focuses on volatile distribution during the magma ocean stage produced by the Moon-forming impact, which represents a major episode of global mantle melting during the final stage of Earth's accretion.

% Water degassing during solidification.
The fate of volatiles, including water, during magma ocean solidification largely depends on whether melts are trapped within the solidifying mushy layer (a partially molten, rheologically solid region; Fig.~\ref{fig:contour}a). Although bridgmanite may retain more water than previously suggested \citep{Lu2025}, a substantial fraction of water is still expected to partition into the residual melt during solidification. If melt percolates efficiently toward the surface, the surface magma ocean would be enriched in volatiles, triggering efficient degassing. Slow melt percolation, in contrast, can sequester residual melt and its dissolved volatiles in the deep mantle, segregating them from the surface reservoir. Retention and solidification of such volatile-rich melt within the solidifying mush would therefore lead to a strongly hydrated mantle, a possibility suggested for Earth \citep{Hier-Majumder2017} and recently for Mars \citep{Sim2024}, whereas its expulsion will lead to a dry mantle and an abundant surface water reservoir \citep{Elkins-Tanton2008, Salvador2017}. Which outcome prevails depends on the competition between melt percolation and solidification, although both timescales remain controversial and have been subject to a wider range of estimates. In addition, compositional mixing within the mush can counteract fractionation by melt percolation, which further complicates predicting the outcome.

% Evolution after magma ocean
This initial volatile distribution could influence the long-term surface volatile budget through mantle degassing. The presence of water oceans is suggested to be a key to enabling plate tectonics \citep{Korenaga2007, Gerya2008}, whereas planets that operate in a stagnant-lid regime degasses less efficiently \citep{Miyazaki2022b}. A planet starting with a water-poor surface may therefore continue to have a limited volatile supply from the interior, implying that a planet's initial water distribution could shape its long-term water budget.

% Gibbs free energy
In this study, the competition between solidification and melt percolation is investigated by modeling the evolution of a solidifying mushy layer within a coupled magma ocean-atmosphere system. A key feature of the model is the calculation of equilibrium compositions at each depth and time step using a thermodynamic database \citep{Miyazaki2019a}. Within this framework, Gibbs energy minimization provides melt fraction, adiabatic gradients, and melt and solid densities self-consistently, all of which are essential for assessing gravitational instability and determining the direction and magnitude of melt migration.

This treatment of major-element thermodynamics matters because the cooling rate of the mush depends on the stability of the density structure, controlled by the thermal and compositional profile of the magma ocean, and the transport of volatile-rich residual melt depends sensitively on the melt-solid density contrast. Both evolve dynamically with temperature, pressure, and composition. Recent experimental and first-principles studies suggest that silicate melt can be denser than coexisting solids in the lower mantle, especially at low melt fractions \citep{Nomura2011, Dragulet2024}. Such density changes can fundamentally alter the direction and efficiency of melt migration, and therefore the redistribution of volatiles during magma ocean solidification. By calculating these quantities directly from thermodynamic relations rather than prescribing them through ad hoc parameterizations, the model provides a self-consistent description of the coupled thermochemical evolution of a solidifying magma ocean.

% Summary
While a number of magma ocean-atmosphere models have been developed to date \citep[e.g.,][]{Lichtenberg2026, Nicholls2026}, such compositional controls on melt and volatile transport, and their feedback on the dynamic evolution of the mushy layer, are yet to be investigated. I show that volatile sequestration in the deep mantle severely limits the degassing of water into the atmosphere, weakening its greenhouse effect and sustaining the efficient cooling that drove the sequestration in the first place. This sustained efficient cooling also drives rapid solidification, resulting in negligible compositional differentiation and the absence of a thick basal magma ocean, which has implications for the long-term thermal and chemical evolution of Earth's interior.

\section{Methods}
% Overview of the model
A 1-D thermochemical evolution model of a coupled atmosphere-mantle system is solved during magma ocean solidification. The mantle is discretized into 200 evenly spaced grids, and temperature along with MgO-FeO-SiO$_2$ ternary compositions are tracked at each depth. Mineralogy and melt fraction are computed using Gibbs energy minimization with a combined thermodynamic database, which incorporates solid phase data from \cite{Stixrude2011} and melt phase data from \cite{Miyazaki2019a}. The results of the minimization are used to determine various thermodynamic parameters used in the following equations for thermal evolution and melt percolation.

I begin the calculation with a mantle potential temperature of 3000~K, making the mantle entirely in a rheologically liquid state and continue until the surface temperature falls below 1800~K. A layer transitions into a mushy layer occurs when its melt fraction, $\phi$, decreases below a critical threshold of 0.4 \citep{Solomatov2015}. The thermal evolution of each mantle layer is governed by the energy balance:
\begin{equation} \label{eq:T}
	\rho \left( C_p + \Delta h \frac{\partial \phi}{\partial T} \right) \frac{\partial T}{\partial t} = \frac{1}{r^2} \frac{\partial}{\partial r} \left( - r^2 F_s  + \Delta h J_m \right),
\end{equation}
where $\rho$ is density, $C_p$ is heat capacity, $\Delta h$ is the enthalpy change upon melting, $T$ is temperature, $r$ is radial distance from the planetary center, $t$ is time, $F_s$ is the heat flux, and $J_m$ is the mass flux due to the gravitational separation of melt and solid phases. 

The heat flux within the magma ocean, $F_{s}$, is given by 
\begin{equation}
	F_s = - \rho C_p \kappa_h \left[ \frac{\partial T}{\partial r} - \left( \frac{\partial T}{\partial r} \right)_s \right] ,
\end{equation}
where the eddy thermal diffusivity, $\kappa_h$, is estimated from mixing length, $l$ \citep{Sasaki1986}:
\begin{equation} \label{eq:kappah}
	\kappa_h = - \frac{g l^4}{18 \eta_s} \left[ \frac{\partial \rho}{\partial r} - \left( \frac{\partial \rho}{\partial r} \right)_s \right],
\end{equation}
where $l$ is determined from the distance to the nearest thermal boundary \citep{Wagner2019}. All thermodynamic properties, including $\phi$, $\rho$, $C_p$, $\alpha$: thermal expansivity, $(\partial T/\partial r)_s$: adiabatic temperature gradient, and $(\partial \rho/\partial r)_s$: adiabatic density change, are calculated self-consistently using the thermodynamic models. This formulation assumes that the parcel velocity is set by Stokes flow \citep{Sasaki1986} and generalizes previous studies by accounting for compositional as well as thermal buoyancy. It reduces to the following under a uniform composition \citep{Abe1997, Bower2018}:
\begin{equation} \label{eq:kappahT}
 	\kappa_h = \frac{\alpha \rho g l^4}{18 \eta_s} \left[ \frac{\partial T}{\partial r} - \left( \frac{\partial T}{\partial r} \right)_s \right].
\end{equation}
Viscosity of the rheologically solid region of the mantle, $\eta_s$, is described as
\begin{equation} \label{eq:viscosity}
	\eta_s = \eta_0 \exp \left( \frac{E}{R} \left( \frac{1}{T} - \frac{1}{T_0} \right) \right) \exp (-26 \phi),
\end{equation}
where $E$ is the activation energy (300~kJ/mol), $R$ is the universal gas constant, and $T_0$ is the reference temperature. The reference viscosity, $\eta_0$, is set at $10^{19}$ and $10^{21}$~Pa~s in the upper and lower mantle, respectively, along an adiabat with a potential temperature of 1350~$^\circ$C. The final exponential term accounts for viscosity reduction due to partial melting \citep{Mei2002}. 

The surface temperature is calculated so that the heat flux at the surface matches the radiative flux at the top of the atmosphere. The radiative flux is computed from a 1-D radiative-convective atmospheric profile using the radiative transfer code petitRADTRANS \citep[][details in Appendix~\ref{sec:atmos}]{Molliere2019}. The atmosphere is composed of H$_2$O and CO$_2$, and their partitioning between the atmosphere and the interior follows that described in \cite{Miyazaki2022b}.

The percolative transport of residual melts through the partially molten mushy layer drives heat transport and compositional fractionation within the mantle \citep{Abe1997, Miyazaki2019b}. Because water behaves incompatibly during melting, this melt transport progressively dries out the mantle mantle. The relative percolation velocity is given by
\begin{equation} \label{eq:perc}
	v_\mathrm{perc} = \frac{1-\phi}{\phi} \frac{k_m (\rho_s - \rho_l) g}{\mu_l},
\end{equation}
where $\rho_s - \rho_l$ is the density contrast between solid and melt, $\mu_l$ is melt viscosity, and $k_m$ is permeability, which is estimated using a simple tube model, $k_m = k_0 \phi^2$, with $k_0$ scaled to the square of grain size \citep{Turcotte2002}. The corresponding mass flux is
\begin{equation}
	J_m  = \phi (1-\phi) \frac{\rho_s \rho_l}{\rho} v_\mathrm{perc}, % = \phi \rho_l v_l
\end{equation}
where $\rho$ is the bulk density. It is noted that Eq.~(\ref{eq:perc}) overestimates the transport efficiency of melt, and thus of dissolved volatiles, because it neglects resistance of the solid matrix against compaction \citep{Hier-Majumder2017}. The timescale for matrix compaction, however, is longer than the complete solidification, so this simplification overestimates melt escape and makes the predicted water retention a conservative estimate; this is discussed more in detail in Section~\ref{sec:compact}. 

The compositional evolution of a component $i$ is given by
\begin{equation} \label{eq:comp}
	\rho \frac{\partial c_i}{\partial t} = \frac{1}{r^2} \frac{\partial}{\partial r} \left( r^2 \left(- \frac{1 - K_i}{(1-\phi)K_i + \phi} c_i J_m + \rho \kappa_h \frac{\partial c_i}{\partial r} \right) \right),
\end{equation}
where $c_i$ is the mass fraction of the component $i$ and $K_i$ is the partition coefficient between melt and solid phases. Partition coefficients for major elements are computed self-consistently from Gibbs energy minimization, while a constant value of 0.001 is assumed for water. The last term represents compositional homogenization by convective mixing, assuming equal eddy diffusivities for heat and chemical transport \citep{Sasaki1986}. Equations~(\ref{eq:T})-(\ref{eq:comp}) are solved using a finite-difference scheme with the time step chosen to satisfy the stability criterion for diffusion and the CFL condition.

\section{Results} % Solidification of the solid mantle.
\begin{figure}
	\centering
	\includegraphics[width=0.42\textwidth]{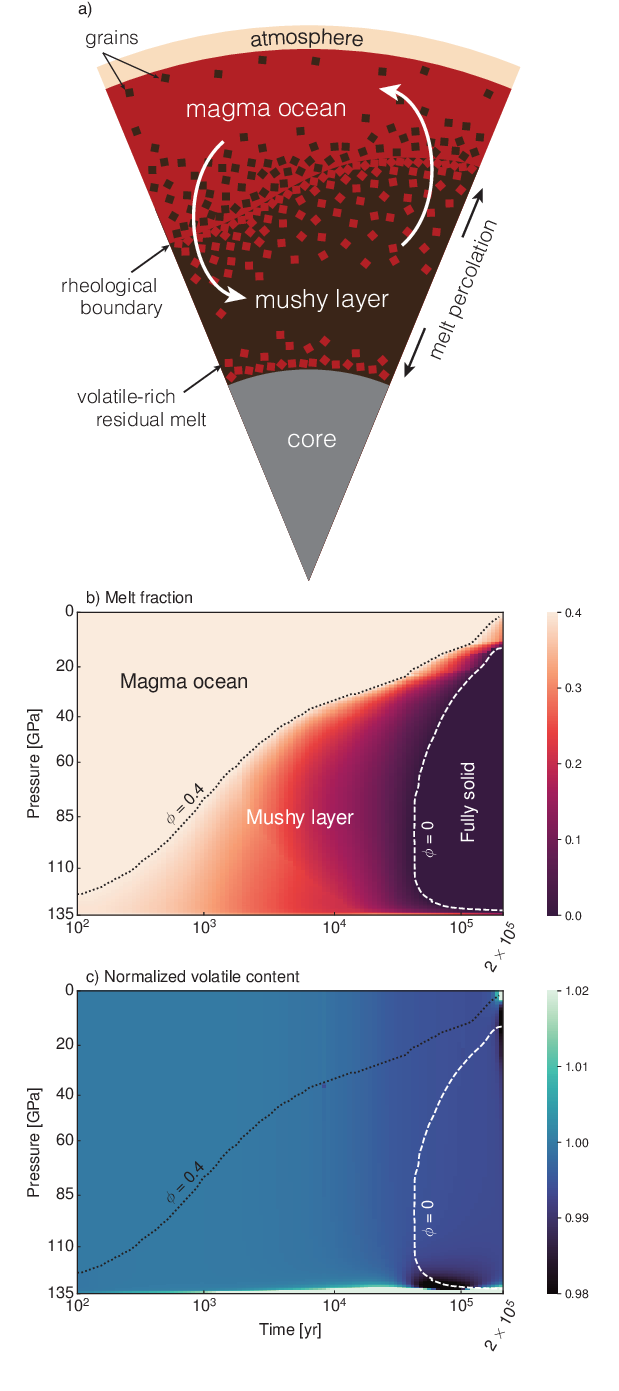}\\
	\caption{(a) Schematic illustration of the mantle during magma ocean solidification. The magma ocean (red) solidifies from the bottom upward and transitions into a rheologically solid mushy layer (brown). The rheological boundary is marked by the critical melt fraction and is not a material boundary, allowing efficient material exchange between the two layers. (b) Evolution of the melt fraction profile, with darker colors indicating lower melt fractions. The dashed and dotted lines denote the rheological boundary and the boundary of the fully solidified region, respectively. The lower mantle solidifies completely while the surface magma ocean persists. (c) Evolution of the normalized volatile content profile. The color scale spans only 0.98–1.02 to highlight the limited volatile fractionation throughout most of the mantle until solidification is complete. Enrichment is localized near the core–mantle boundary, where the volatile content increases by up to $\sim$20\%, while enrichment near the surface reaches $\sim$2\% right before the surface solidifies.}
	\label{fig:contour}
\end{figure}

Fig.~\ref{fig:contour}b illustrates the solidification sequence of the magma ocean for the reference model (matrix grain size of 1~mm and a melt viscosity of 10~Pa~s). The initial volatile inventory of the bulk silicate Earth is set to 400~ppm H$_2$O (1.2 ocean mass) and 200~ppm CO$_2$, producing an initial atmosphere dominated by CO$_2$ with a surface pressure of $\sim$116~bar. Under the adopted thermodynamic model, the magma ocean solidifies from the base of the mantle upward, forming a growing mushy layer. 

Despite the persistence of a molten surface magma ocean, the lower mantle rapidly reaches complete solidification, driven by efficient cooling from continuous gravitational instability. Because residual melt cannot percolate through a fully solidified region, chemical differentiation, including volatile transport, ceases once a region solidifies. As solidification and homogenization outpace melt segregation, the mantle retains close to its initial composition, trapping a substantial fraction of water in the solidified interior. The resulting limited fractionation yields negligible water degassing \citep{Miyazaki2022b} and a vanishingly thin basal magma ocean above the core-mantle boundary (CMB), in contrast to recent studies suggesting a long-lived basal melt layer \citep{Caracas2019, Ballmer2025}. The mechanism behind this behavior, and its dependence on model assumptions, is examined below.

% Figure 1

\subsection{Thermal evolution of the mushy layer} \label{sec:kappah}
\begin{figure}
	\centering
	\includegraphics[width=0.4\textwidth]{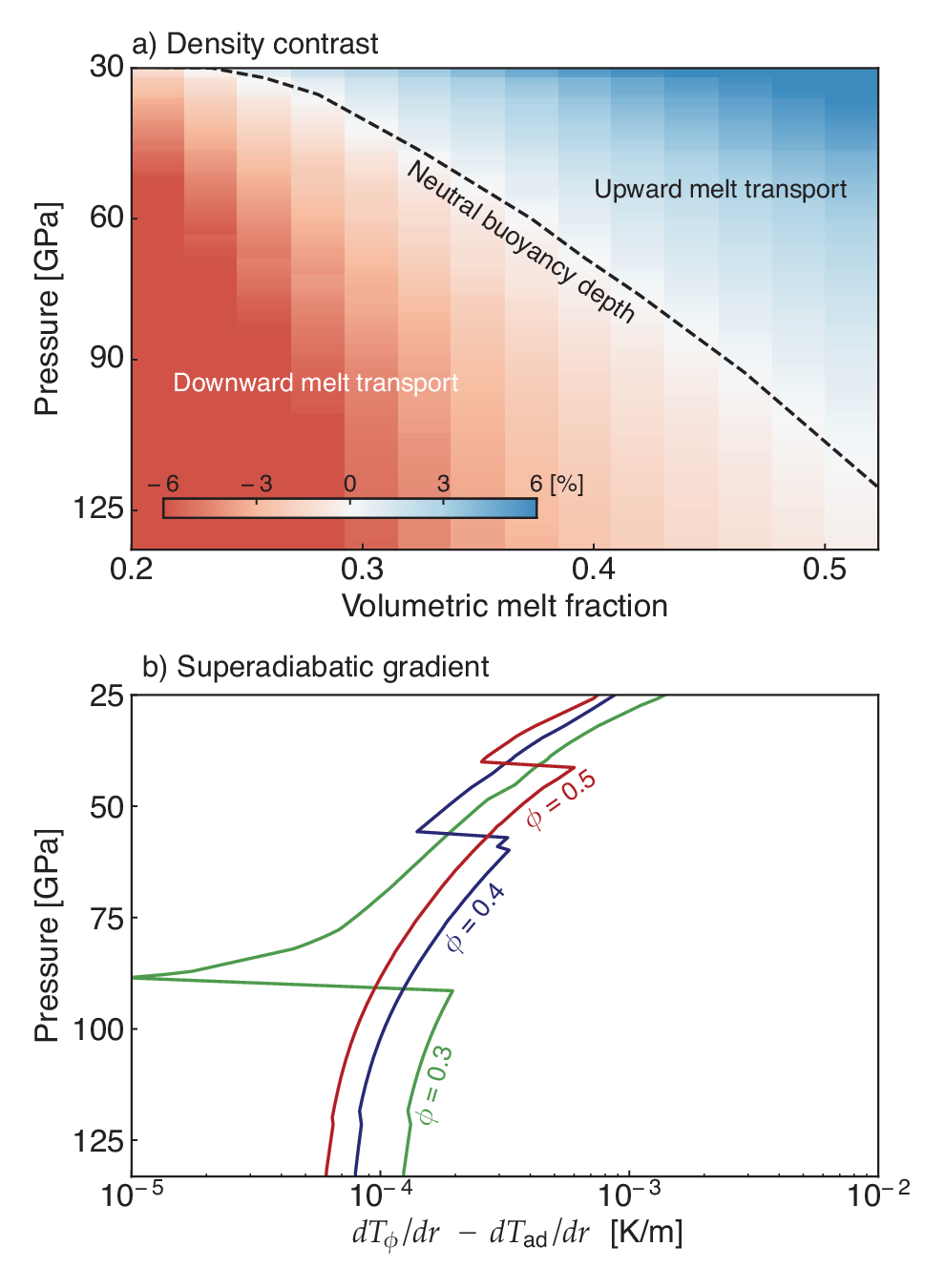}\\
	\caption{Thermodynamic controls on melt buoyancy and mushy layer instability, calculated from Gibbs energy minimization. (a) Density contrast between coexisting solid and melt $(\rho_s - \rho_l)/\rho$ as a function of pressure and melt fraction. Positive difference indicates denser solid than melt shown in blue. The dashed line marks the neutral buoyancy depth. (b) Deviation of the constant-$\phi$ temperature gradient from the adiabatic temperature gradient, $dT_\phi/dr - \left( dT/dr \right)_s$, shown for $\phi$ = 0.5 (red), 0.4 (blue), and 0.3 (green). Positive values indicate that the melting curve steepens faster than the adiabat, driving the gravitational instability of the mushy layer (Section~\ref{sec:kappah}). }
	\label{fig:density}
\end{figure}

The lower mantle's rapid, complete solidification results from efficient heat loss through the growing mushy layer. The cooling rate is controlled by the effective thermal diffusivity $\kappa_h$, which depends primarily on the mixing length and the degree of superadiabaticity. Early in mush formation, the layer is thin, and its temperature profile remains close to that set by the rheological transition, tracking the adiabat closely because the slopes of the melting curve and the adiabat are nearly equal at high pressures \cite[Fig.~\ref{fig:density}a,][]{Mosenfelder2009}. This near-adiabatic profile keeps $\kappa_h$ small, and the mush cools slowly at first. 

As the mush thickens, however, the mixing length increases substantially, and because $\kappa_h$ scales with the fourth power of mixing length, heat transport becomes increasingly more efficient. Simultaneously, the melting-curve gradient strongly diverges from the adiabatic gradient as pressure decreases, most steeply in the mid-mantle, where the melting temperature rises steeply with pressure (Fig.~\ref{fig:density}a). The newly formed mush thus becomes progressively more gravitationally unstable as it thickens, driving large-scale overturn that further amplifies heat transport.

This cooling efficiency stands out when compared with the case in which the mushy layer loses heat through convection. For example, for a mushy layer thickened to $L = 2000$~km, the heat loss at the mush top through gravitational instability reaches $F_\mathrm{GI} = 10^4\, \mathrm{W\, m^{-2}}$ in the reference case (see~Appendix~\ref{sec:scaling} for details). This can be 5-6 orders of magnitude larger than the convective heat loss predicted by boundary layer theory \citep{Solomatov2015},
\begin{equation} \label{eq:Fconv}
F_\mathrm{conv} = 0.089\, \frac{\rho C_p \kappa \Delta T}{L} Ra^\beta \sim 0.1~\mathrm{W\, m^{-2}},
\end{equation}
where $\kappa$ is the thermal diffusivity, $\Delta T$ is the superadiabatic temperature increase across the mushy layer, $Ra$ is the Rayleigh number of the mushy layer, and $\beta$ is a scaling exponent \cite[$\beta \sim 1/3$;][]{Solomatov2015}.

This discrepancy reflects the permeability of the rheological boundary between the mushy layer and the overlying magma ocean. Diapirs of rising mush attain higher melt fraction as they ascend, and once melt fraction exceeds a threshold, the diapir merges with the magma ocean above. The rheological boundary thus does not trap upwelling material the way a thermal boundary layer would, allowing efficient heat transport and mixing across it. This is reflected in Equation~(\ref{eq:kappah}), which yields $F_\mathrm{GI} \sim Ra$, far higher than convective scaling predicts (Appendix~\ref{sec:scaling}). The convective heat loss scaling instead assumes an impermeable boundary with a thermal boundary layer, but the two layers are compositionally similar and advection is not impeded here (Fig.~\ref{fig:contour}a). This efficient cross-boundary transport, driven by gravitational instability within the entire mantle, sustains rapid cooling past the rheological transition and drives complete solidification of the lower mantle while the surface remains molten.

% Figure 2

\subsection{Water retention in the solidified layer} \label{sec:retention}
A major consequence of the rapid solidification of the mushy layer is the suppression of residual melt escape. In the reference model, the lower mantle below 50~GPa is completely solidified by 58~kyr (Fig.~\ref{fig:contour}b). % 40 GPa, 73kyr
Percolation of residual melt, however, proceeds far more slowly than this: the percolation velocity is $\sim$10~m/yr at $\phi=30\%$ and decreases further as the mantle solidifies (Equation~(\ref{eq:perc})). Even at this velocity, the timescale for melt to percolate from the CMB to 50~GPa depth is $\sim$180~kyr, which is already longer than the solidification timescale. Because melt escape becomes progressively less efficient at low melt fraction, residual melt largely solidifies in place within the mushy matrix rather than percolating out, trapping its dissolved volatiles in the lower mantle.

\begin{figure}
	\centering
	\includegraphics[width=0.45\textwidth]{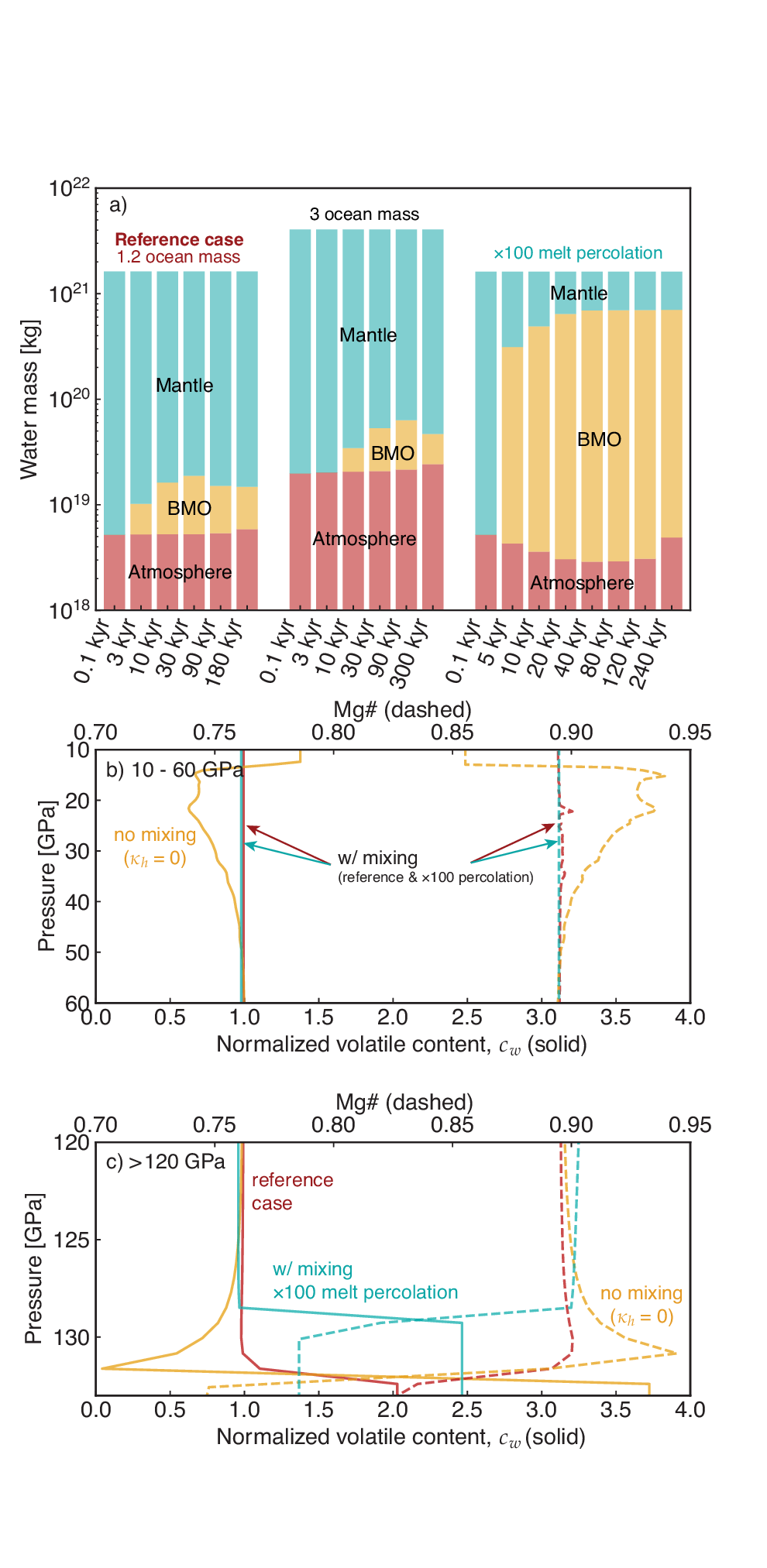}
	\caption{(a) Partitioning of the initial water inventory among the atmosphere (red), basal magma ocean (BMO, yellow), and remaining mantle (blue) as a function of time, for initial water inventories of 1.2 (left; reference case) and 3 ocean masses (middle). A case with 100 times more efficient melt percolation is also shown (right). Bar height gives the total water mass on a logarithmic scale. In the first two cases, the vast majority of the water remains in the solid mantle, with a small, slowly growing fraction residing in the BMO.
(b, c) Profiles of normalized volatile content $c_w$ (solid lines, bottom axis) and bulk Mg\# (dashed lines, top axis) at 100~kyr, comparing the full model (red) with a case in which compositional mixing is artificially suppressed by setting $\kappa_h = 0$ (yellow), for (b) the 20-60~GPa and (c) the 120-135~GPa depth ranges. Fractionation of major elements and volatiles at the top and bottom edges of the mushy layer is significantly more pronounced when $\kappa_h = 0$ is imposed. The profile for the case with 100 times more efficient melt percolation is also shown at 1~kyr (blue), where fractionation is more pronounced and a BMO is already developing.}
	\label{fig:profile}
\end{figure}

Rapid cooling not only leaves little time for percolation, but also causes efficient mixing and compositional homogenization, which directly suppresses differentiation. Whereas melt percolation drives compositional differentiation and volatile depletion, compositional mixing between the magma ocean and the mushy layer continually counteracts this process. The mixing term $\kappa_h\,dc/dr$ acts to readily eliminate percolation-driven fractionation. An order-of-magnitude comparison of the terms in Equation~(\ref{eq:comp}) shows that, for $\kappa_h \sim 250~\mathrm{m^2\, s^{-1}}$ (Appendix~\ref{sec:scaling}), mixing erases compositional difference larger than a 0.1\% relative difference over 1000~km. The volatile concentration indeed changes by less than $\sim$2\% from its initial value, except in the near-surface region and just above the CMB (Fig.~\ref{fig:contour}c), where the eddy diffusivity becomes smaller closer to the boundary. Setting $\kappa_h = 0$ in Equation~(\ref{eq:comp}) removes the mixing, and the solid mantle then retains substantially less water than in the full model (Fig.~\ref{fig:profile}b, c), indicating that homogenization is a first-order control on water retention.

Homogenization is especially effective at preventing volatile enrichment in the surface magma ocean, and here the direction of melt transport matters. In the deep mantle, Fe-rich residual melt is denser than the coexisting solid and percolates downward, creating a denser layer near the CMB and leaving the overlying, melt-depleted layer lighter \citep[Fig.~\ref{fig:density},][]{Nomura2011}. In the adopted thermodynamic model, melt percolates downward below 68~GPa at the rheological transition ($\phi\,=\,$40\%), in agreement with the model of \cite{Dragulet2024}. This stable stratification suppresses further homogenization by gravitational instability driven by the superadiabatic temperature profile, and sequesters volatile-rich melt at the base of the mantle (Fig.~\ref{fig:profile}c). Once the rheological front reaches shallow depths, however, the melt becomes lighter than the coexisting solid. Upward melt transport then carries iron into the surface magma ocean, increasing its density relative to the underlying mush and destabilizing the layering. This enhances mixing between the two layers, homogenizes the mantle, and negates the volatile enrichment that would otherwise accumulate at the surface. 

The percolation of residual melt not only affects the compositional evolution but also the overall heat transport efficiency, by creating density stratification, effectively coupling the thermal and compositional evolution. Residual melt percolation is, in turn, affected by the thermal evolution, indicating a feedback loop between these processes. Their co-evolution determines whether volatiles and major elements are fractionated or preserved, highlighting the importance of a self-consistent treatment of the thermal and compositional evolution.

% Figure 2

\subsection{Co-evolution of melt trapping and magma ocean cooling}
The combination of rapid solidification, slow percolation, and efficient homogenization results in negligible volatile loss from the solidifying mantle. Volatiles do not concentrate in the remaining magma ocean as solidification proceeds, so the overall volatile profile changes little. With little change in the volatile concentration near the surface, additional degassing to the atmosphere during solidification remains minimal. While CO$_2$ predominantly resides in the atmosphere, more than 99\% of the water inventory is dissolved in the magma ocean following the giant impact \cite[Fig.~\ref{fig:profile}a,][]{Miyazaki2022b}. Retaining this water in the interior limits the greenhouse effect of the atmosphere, which reduces atmospheric blanketing and increases the heat flux out of the magma ocean, promoting efficient cooling of the mushy layer. The long solidification timescales predicted in previous studies result from strong blanketing by degassed water, particularly during the final stage of solidification \citep{Hamano2013, Salvador2017}. Using the same mixing-length approach, \cite{Abe1997} likewise found rapid solidification of the lower mantle, whereas strong blanketing by a steam atmosphere slowed solidification of the upper mantle. Water sequestration in the mantle, however, makes this steam-atmosphere scenario unlikely.

Degassing during solidification is therefore part of a feedback involving radiative heat loss, solidification of the mushy layer, and volatile-rich melt percolation. Efficient radiative cooling sustains rapid solidification of the mushy layer, which promotes compositional homogenization through mixing and also leaves insufficient time for melt escape. As a result, volatiles remain in the mushy layer, keeping water in the interior rather than degassing it, which in turn maintains efficient radiative cooling throughout solidification.

Although this melt-trapping induced positive feedback reinforces the rapid solidification of the magma ocean, solidification can remain fast even when melt percolates more efficiently than assumed in the reference case. When the ratio of permeability to melt viscosity ($k_m/\mu$) is assumed to be 100 times larger, melt percolation outpaces solidification and homogenization, depleting volatiles from the mushy layer and transporting them to the surface and basal magma oceans (BMOs) (Fig.~\ref{fig:profile}a). During the solidification of the lowermost mantle, however, the melt is transported downward \citep{Caracas2019, Dragulet2024}, delivering Fe- and volatile-rich melt to the BMO (Fig.~\ref{fig:profile}c). Because of the Fe-rich composition of the BMO, the volatiles transported there remain trapped until complete solidification. This depletes the solidifying mushy layer of Fe and volatiles, and homogenization through mixing then also depletes the surface magma ocean and the atmosphere of volatiles (Fig.~\ref{fig:profile}b). The resulting volatile depletion at the surface keeps the surface dry and maintains rapid solidification of the magma ocean. Once the mushy layer reaches shallower depths, upward percolation begins to enrich the surface magma ocean in volatiles. The transport of Fe-rich melt to the surface magma ocean, however, creates an unstable density structure, which drives efficient mixing between the surface magma ocean and the mushy layer (Section~\ref{sec:retention}). The enrichment therefore proceeds only gradually, limiting volatile degassing and maintaining a relatively dry atmosphere throughout the evolution. Even when percolation is fast, downward melt transport thus allows rapid solidification of the magma ocean to be maintained.

\section{Discussion}
\subsection{The percolation within the solidifying mush} \label{sec:compact}
The percolative melt velocity is determined by the melt viscosity and permeability, but resistance to matrix compaction can limit the transport efficiency. The high temperatures during magma ocean solidification initially keep the solid viscosity low enough that the compaction length ($\sqrt{k_m \eta_s / \mu_l \phi}$) remains much smaller than the grid spacing used here ($\sim$15~km). As the mantle cools and the melt fraction becomes small, however, the compaction length grows to $>$100~km. Compaction resistance thus becomes a limiting factor \cite{Korenaga2025d}, further slowing percolation at very low melt fractions relative to estimates from the tube model. Because the model does not include this additional slowdown, it likely overestimates melt mobility, and the predicted water content within the solidifying mantle can be considered a lower bound. It is noted that, even though the model likely underestimates melt retention, it predicts near-complete melt retention in the reference case, which is higher than the estimate of \cite{Hier-Majumder2017}. The melt-trapping framework of \cite{McKenzie2011} suggests that more melt is trapped as freezing becomes faster than compaction, as is the case here owing to the rapid solidification driven by gravitational instability. 

The degree of melt retention ultimately depends on the grain size of the solid matrix, $d_g$ (Fig.~\ref{fig:profile}b, c). This is a prescribed parameter in this study, but in reality it evolves continuously through two competing processes: grain growth and grain-size reduction by shear deformation. These can be described by the following evolution equation for the mean grain size \citep{Solomatov1993c, Bercovici2012}:
\begin{equation}  \label{eq:grain_evolution}
  \frac{dd_g}{dt}  = \frac{\alpha D}{3d_g^{2}} -  \frac{f d_g^{2} \Psi}{3\sigma},
\end{equation}
where the first term describes grain growth by Ostwald ripening, $D$ is the diffusivity in the melt, and $\alpha = 2\sigma v_m / (R T)$ is the capillary parameter, with $\sigma$ the grain-boundary surface tension and $v_m$ the molar volume. In the second term, $f$ is the fraction of deformation work partitioned into surface energy and $\Psi$ is the deformation work rate. The two terms balance at the steady-state grain size, $d_{g,0} = (\alpha D \sigma / f \Psi)^{1/4}$, where $\Psi$ is estimated from the shear across the mixing length, $\Psi = \eta_s (\kappa_h/l^2)^2$. Using $\sigma = 0.1~\mathrm{N\,m^{-1}}$, $v_m = 2 \times 10^{-5}~\mathrm{m^3\,mol^{-1}}$, $f = 10^{-5}$, and $\Psi = 10^{-3}~\mathrm{W\,m^{-3}}$, the steady-state grain size is $\sim 10^{-4}$-$10^{-3}$~m, smaller than the value assumed in the reference case. This suggests that active mixing within the mushy layer can keep the grain size small, sequestering melt and volatiles within the solidifying layer.

\subsection{Sensitivity to melting curve topology}
In this study, the mushy layer grows from the core-mantle boundary because the melting curve remains superadiabatic throughout the mantle. Recent studies, however, propose that the melting curve becomes subadiabatic in the deeper mantle \citep{Mosenfelder2009}, in which case the mushy layer would first appear in the mid-mantle \citep{Labrosse2007, Bower2018}. Although a subadiabatic mid-mantle mushy layer would temporarily act as a thermal blanket for the lowermost mantle, it would become unstable once it expanded upward into depths where the melting curve is strongly superadiabatic. Mushy material crystallized at 25-40~GPa would be strongly gravitationally unstable and could sink through the subadiabatic mid-mantle mush to reach the core-mantle boundary. Gravitational instability may therefore develop throughout the mantle even under this alternative melting-curve topology, although its timing and depth of onset would differ from the reference scenario. The efficiency of this process has yet to be assessed quantitatively and will be investigated in future work.

Solidification within the upper mantle also requires attention, because the melt model used here is calibrated for the lower mantle \citep{Miyazaki2019a}. The adopted model does not accurately represent melting behavior in the upper mantle and, moreover, is limited to the MgO-FeO-SiO$_2$ ternary composition. Melting in the upper mantle is affected by Al and Ca, neither of which is considered in this study. The melt structure may also change between the upper and lower mantle \citep{Funamori2010}, which would alter the density contrast between melt and solid and thereby affect melt and volatile transport in the mushy layer of the upper mantle \citep{Stolper1981}. A more detailed study of upper-mantle solidification is needed to quantify how these factors affect degassing and compositional evolution during magma ocean solidification.

\section{Implications for early Earth evolution}
Volatile sequestration in the deep mantle through melt trapping also implies limited stratification of major elements and a thin BMO in the reference case. The BMO has been actively discussed in recent studies as a potentially geochemically distinct reservoir \citep{Labrosse2007, Mukhopadhyay2019}. The fractional solidification of a BMO, however, is likely to produce an extremely density-stratified structure that is inconsistent with the present-day mantle structure inferred from seismic observations \citep{Deng2025}. Several mechanisms have been proposed to resolve this discrepancy by rehomogenizing the reservoir \citep{Deng2025, Ballmer2025} but these typically require a specific set of conditions to match the present-day structure. This study instead suggests that the BMO may have been thin, if not negligible, from the beginning, potentially removing the need for a separate rehomogenization mechanism. A small hidden basal reservoir may still exist, which could maintain a small primordial geochemical signature in the deep mantle that persists for 4~Gyr. This conclusion depends on the efficiency of melt percolation, and a more prominent BMO would be expected if percolation were substantially faster than assumed here.

By incorporating Gibbs energy minimization into a mushy-layer evolution model, this study solves for the sequestration of melt and volatiles within the mushy layer self-consistently. Rapid solidification and efficient mixing driven by gravitational instability together prevent melt from percolating out of the mushy matrix, so that residual melt solidifies in place. As a result, volatile depletion and compositional fractionation remain limited throughout most of the mantle, additional degassing during solidification is minimal, and the BMO is thin. Because water stays trapped in the mantle rather than degassing, the surface after solidification would be water-poor, which could shift Earth toward a stagnant-lid regime \citep{Korenaga2007, Gerya2008}. The later emergence of surface oceans in such a world remains to be explained, and may be attributed to efficient mantle-surface crustal recycling via plate tectonics \citep{Korenaga2018b, Nimmo2026}, which would require a transition out of the stagnant-lid regime.

\appendix
\section{Atmospheric structure and radiative heat flux} \label{sec:atmos}
The atmospheric partial pressure of volatile species $i$ is calculated from the volatile concentration in the surface magma according to its solubility. The solubilities of H$_2$O and CO$_2$ are parameterized as follows \cite{Blank1994, Lichtenberg2021a}:
\begin{equation}
p_\mathrm{H_2O} = \left( \frac{c_\mathrm{H_2O}}{6.8 \times 10^{-6}} \right)^{1.42},
\end{equation}
\begin{equation}
p_\mathrm{CO_2} = \frac{c_\mathrm{CO_2}}{4.4 \times 10^{-10}},
\end{equation}
where $p_i$ is the partial pressure of species $i$ in Pa and $c_i$ is its concentration in the magma in wt\%. Some models indicate higher solubility for both H$_2$O and CO$_2$ \cite{Papale1997, Gardner1999}, but the least soluble model is adopted to obtain a lower-bound estimate of the water amount after magma ocean solidification. The variables $p_i$ and $c_i$ are determined from the following mass balance \cite{Bower2019}:
\begin{equation}
\phi_s c_i M_\mathrm{MO} + \frac{\mu_i}{\bar{\mu}} \frac{4 \pi r_p^2}{g} p_i = m_i,
\end{equation}
where $\phi_s$ is the melt fraction at the surface, $M_\mathrm{MO}$ is the mass of the rheologically liquid magma ocean, $\mu_i$ is the molar mass of species $i$, $\bar{\mu}$ is the average molar mass of the atmosphere, $r_p$ is the planetary radius, $g$ is the gravitational acceleration, and $m_i$ is the total mass of volatile $i$ in the combined magma ocean and atmosphere system. The total volatile inventory $m_i$ is initially the product of the mantle mass and the preset bulk silicate mantle concentration, and it decreases as the mushy layer forms and traps volatiles.

The calculated atmospheric mass and composition are used to construct a 1-D radiative-convective model assuming a plane-parallel structure, with an adiabatic temperature profile in the troposphere and a radiative profile above it \cite{Miyazaki2022b}. The atmosphere is assumed to be transparent to stellar radiation, and the outgoing radiative flux at the top of the atmosphere is calculated with the radiative transfer code petitRADTRANS \cite{Molliere2019}. The surface temperature is then determined such that the convective heat flux from the magma ocean equals this radiative flux. Because the magma ocean emits substantially in the visible, the resulting surface heat flux is larger than that predicted by gray-atmosphere models \cite{Nakajima1992, Miyazaki2022b}.

\section{Scaling for gravitational instability driven heat loss} \label{sec:scaling}
\begin{figure}
	\centering
	\includegraphics[width=0.7\textwidth]{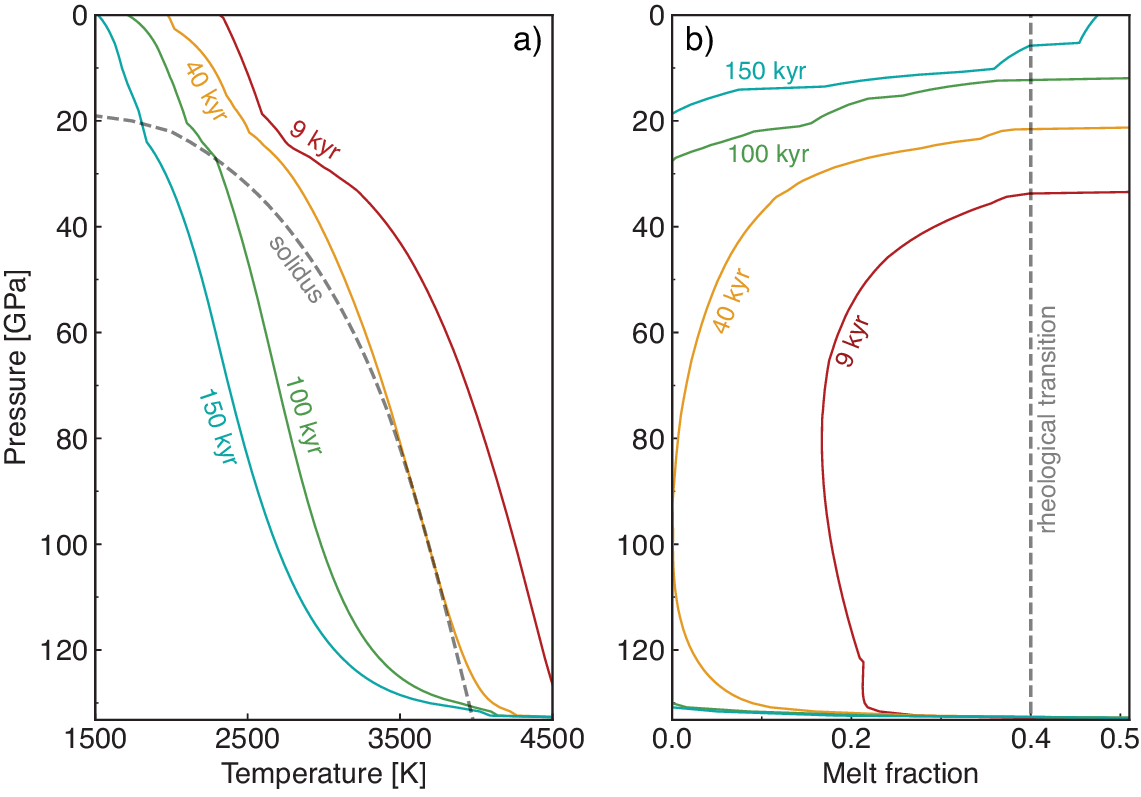}\\
	\caption{The profiles of (a) temperature and (b) melt fraction with depth for the reference case ($d_g$=1~mm and $\mu_l$=10~Pa\,s) at 9 (red), 40 (orange), 100 (blue), and 150~kyr (green). The solidus curve calculated using the model of \cite{Miyazaki2019a} is plotted in (a) (dashed), and the critical melt fraction for the rheological transition is shown in (b). The profiles in (b) correspond to the contours shown in Fig.~\ref{fig:contour}b, and the values presented in Appendix~\ref{sec:scaling} are calculated from the 9~kyr profile.}
	\label{fig:SI}
\end{figure}

The heat flux presented in Section~\ref{sec:kappah} is estimated from the thermal structure of the mushy layer in the reference model at $t = 9000$~yr (Fig.~\ref{fig:SI}). The physical properties at the top of the mushy layer are $\alpha\,$=\,$5 \times 10^{-5}~\mathrm{K^{-1}}$, $\eta_s = 3\times10^{14}~\mathrm{Pa\,s}$, and $\partial T/\partial r - (\partial T/\partial r)_s$\,=\,$5 \times 10^{-4}~\mathrm{K\,m^{-1}}$ (Fig.~\ref{fig:density}b). 
The viscosity is calculated from Equation~(\ref{eq:viscosity}), and at the top of the mushy layer (critical melt fraction $\phi = 0.4$), $\eta_s$ is $\sim$6-7 orders of magnitude lower than the reference value. The presence of melt alone reduces the viscosity by a factor of $\exp(-26 \times 0.4)$\,=\,3\,$\times$\,$10^{-5}$, in addition to the two-order-of-magnitude reduction due to the elevated mantle temperature \citep{Mei2002}.

The heat flow driven by gravitational instability can be scaled with the Rayleigh number $Ra\, (= \alpha \rho g L^3 \Delta T / \kappa \eta_s)$, where $\Delta T$ is the superadiabatic temperature increase across the mushy layer of thickness $L$. The eddy diffusivity (Eq.~(\ref{eq:kappah})) can then be approximated as
\begin{equation} \label{eq:kappah_ra}
\kappa_h = \frac{\alpha \rho g l^4}{18 \eta_s} \left[ \frac{\partial T}{\partial r} - \left( \frac{\partial T}{\partial r} \right)_s \right] \simeq \frac{\alpha \rho g l^4}{18 \eta_s} \frac{\Delta T}{L},
\end{equation}
and the instability-driven heat flux becomes
\begin{equation} \label{eq:FGI}
F_\mathrm{GI} \simeq \frac{\rho C_p \kappa_h \Delta T}{L} = 0.056\, \frac{\rho C_p \kappa \Delta T}{L}\, Ra, %\left( \frac{l}{L} \right)^4.
\end{equation}
where the equality holds for $l=L$. Although the superadiabatic gradient set by the melting curve ($5 \times 10^{-4}$~K\,m$^{-1}$) would correspond to $\Delta T \sim 1000$~K across the layer, continuous cooling has made the lower part of the mushy layer colder than the temperature profile set by the melting temperature. The actual superadiabatic temperature difference at $t = 9000$~yr is therefore 1-2 orders of magnitude smaller.

For the same $Ra$, heat loss through convective motion can be predicted using boundary-layer theory \citep[][$F_\mathrm{conv}\sim Ra^\beta$, Eq.~(\ref{eq:Fconv}); $\beta\,\simeq\,1/3$]{Solomatov2015}. The ratio between the two heat fluxes is thus $\sim Ra^{2/3}$, and $F_\mathrm{GI}$ can be many orders of magnitude larger than the convective heat loss. Assuming $\Delta T = 10$~K, the Rayleigh number at $t = 9000$~yr is $\sim 10^{12}$, and the ratio exceeds $10^7$. In reality, the mixing length $l$ is limited by the distance to the nearest boundary, which reduces this ratio by $(l/L)^4 \simeq 0.04$. Even so, $F_\mathrm{GI}$ exceeds the convective heat loss by $\sim$6 orders of magnitude, highlighting the role of gravitational instability in promoting the rapid solidification of the mushy layer.

% Figure S1


\begin{thebibliography}{51}
\expandafter\ifx\csname natexlab\endcsname\relax\def\natexlab#1{#1}\fi
\providecommand{\url}[1]{\texttt{#1}}
\providecommand{\href}[2]{#2}
\providecommand{\path}[1]{#1}
\providecommand{\DOIprefix}{doi:}
\providecommand{\ArXivprefix}{arXiv:}
\providecommand{\URLprefix}{URL: }
\providecommand{\Pubmedprefix}{pmid:}
\providecommand{\doi}[1]{\href{http://dx.doi.org/#1}{\path{#1}}}
\providecommand{\Pubmed}[1]{\href{pmid:#1}{\path{#1}}}
\providecommand{\bibinfo}[2]{#2}
\ifx\xfnm\relax \def\xfnm[#1]{\unskip,\space#1}\fi
%Type = Article
\bibitem[{Abe(1997)}]{Abe1997}
\bibinfo{author}{Abe, Y.}, \bibinfo{year}{1997}.
\newblock \bibinfo{title}{{Thermal and chemical evolution of the terrestrial
  magma ocean}}.
\newblock \bibinfo{journal}{Physics of the Earth and Planetary Interiors}
  \bibinfo{volume}{100}, \bibinfo{pages}{27--39}.
\newblock \URLprefix
  \url{http://linkinghub.elsevier.com/retrieve/pii/S0031920196032293},
  \DOIprefix\doi{10.1016/S0031-9201(96)03229-3}.
%Type = Article
\bibitem[{Ballmer et~al.(2025)Ballmer, Spaargaren, Mallik, C{\'{o}}rdoba,
  Nakajima and Vilella}]{Ballmer2025}
\bibinfo{author}{Ballmer, M.D.}, \bibinfo{author}{Spaargaren, R.J.},
  \bibinfo{author}{Mallik, A.}, \bibinfo{author}{C{\'{o}}rdoba, A.M.C.},
  \bibinfo{author}{Nakajima, M.}, \bibinfo{author}{Vilella, K.},
  \bibinfo{year}{2025}.
\newblock \bibinfo{title}{{Present-day Earth mantle structure set up by crustal
  pollution of the basal magma ocean}}.
\newblock \bibinfo{journal}{Science Advances} \bibinfo{volume}{11},
  \bibinfo{pages}{eadu2072}.
\newblock \DOIprefix\doi{10.1126/sciadv.adu2072}.
%Type = Article
\bibitem[{Bercovici and Ricard(2012)}]{Bercovici2012}
\bibinfo{author}{Bercovici, D.}, \bibinfo{author}{Ricard, Y.},
  \bibinfo{year}{2012}.
\newblock \bibinfo{title}{{Mechanisms for the generation of plate tectonics by
  two-phase grain-damage and pinning}}.
\newblock \bibinfo{journal}{Physics of the Earth and Planetary Interiors}
  \bibinfo{volume}{202-203}, \bibinfo{pages}{27--55}.
\newblock \URLprefix
  \url{http://linkinghub.elsevier.com/retrieve/pii/S0031920112000854},
  \DOIprefix\doi{10.1016/j.pepi.2012.05.003}.
%Type = Incollection
\bibitem[{Blank and Brooker(1994)}]{Blank1994}
\bibinfo{author}{Blank, J.G.}, \bibinfo{author}{Brooker, R.A.},
  \bibinfo{year}{1994}.
\newblock \bibinfo{title}{{Experimental studies of carbon dioxide in silicate
  melts: solubility, speciation, and stable carbon isotope behavior}}, in:
  \bibinfo{editor}{Carrol, M.R.}, \bibinfo{editor}{Holloway, J.R.} (Eds.),
  \bibinfo{booktitle}{Reviews in Mineralogy and Geochemistry}.
  \bibinfo{publisher}{Mineralogical Society of America}, pp.
  \bibinfo{pages}{157--186}.
%Type = Article
\bibitem[{Bower et~al.(2019)Bower, Kitzmann, Wolf, Sanan, Dorn and
  Oza}]{Bower2019}
\bibinfo{author}{Bower, D.J.}, \bibinfo{author}{Kitzmann, D.},
  \bibinfo{author}{Wolf, A.S.}, \bibinfo{author}{Sanan, P.},
  \bibinfo{author}{Dorn, C.}, \bibinfo{author}{Oza, A.V.},
  \bibinfo{year}{2019}.
\newblock \bibinfo{title}{{Linking the evolution of terrestrial interiors and
  an early outgassed atmosphere to astrophysical observations}}.
\newblock \bibinfo{journal}{Astronomy and Astrophysics} \bibinfo{volume}{631},
  \bibinfo{pages}{A103}.
\newblock \DOIprefix\doi{10.1051/0004-6361/201935710},
  \href{http://arxiv.org/abs/1904.08300}{\tt arXiv:1904.08300}.
%Type = Article
\bibitem[{Bower et~al.(2018)Bower, Sanan and Wolf}]{Bower2018}
\bibinfo{author}{Bower, D.J.}, \bibinfo{author}{Sanan, P.},
  \bibinfo{author}{Wolf, A.S.}, \bibinfo{year}{2018}.
\newblock \bibinfo{title}{{Numerical solution of a non-linear conservation law
  applicable to the interior dynamics of partially molten planets}}.
\newblock \bibinfo{journal}{Physics of the Earth and Planetary Interiors}
  \bibinfo{volume}{274}, \bibinfo{pages}{49--62}.
\newblock \URLprefix \url{https://doi.org/10.1016/j.pepi.2017.11.004},
  \DOIprefix\doi{10.1016/j.pepi.2017.11.004}.
%Type = Article
\bibitem[{Caracas et~al.(2019)Caracas, Hirose, Nomura and
  Ballmer}]{Caracas2019}
\bibinfo{author}{Caracas, R.}, \bibinfo{author}{Hirose, K.},
  \bibinfo{author}{Nomura, R.}, \bibinfo{author}{Ballmer, M.D.},
  \bibinfo{year}{2019}.
\newblock \bibinfo{title}{{Melt-crystal density crossover in a deep magma
  ocean}}.
\newblock \bibinfo{journal}{Earth and Planetary Science Letters}
  \bibinfo{volume}{516}, \bibinfo{pages}{202--211}.
\newblock \URLprefix \url{https://doi.org/10.1016/j.epsl.2019.03.031},
  \DOIprefix\doi{10.1016/j.epsl.2019.03.031}.
%Type = Article
\bibitem[{Deng et~al.(2025)Deng, Miyazaki, Yuan and Du}]{Deng2025}
\bibinfo{author}{Deng, J.}, \bibinfo{author}{Miyazaki, Y.},
  \bibinfo{author}{Yuan, Q.}, \bibinfo{author}{Du, Z.}, \bibinfo{year}{2025}.
\newblock \bibinfo{title}{{Deep mantle heterogeneities formed through a basal
  magma ocean contaminated by core exsolution}}.
\newblock \bibinfo{journal}{Nature Geoscience} \bibinfo{volume}{18},
  \bibinfo{pages}{1056--1062}.
\newblock \URLprefix \url{http://dx.doi.org/10.1038/s41561-025-01797-y},
  \DOIprefix\doi{10.1038/s41561-025-01797-y}.
%Type = Article
\bibitem[{Dragulet and Stixrude(2024)}]{Dragulet2024}
\bibinfo{author}{Dragulet, F.}, \bibinfo{author}{Stixrude, L.},
  \bibinfo{year}{2024}.
\newblock \bibinfo{title}{{Partitioning of Iron between (Mg,Fe)SiO$_3$ liquid
  and bridgmanite}}.
\newblock \bibinfo{journal}{Geophysical Research Letters} \bibinfo{volume}{51}.
\newblock \DOIprefix\doi{10.1029/2023GL107979}.
%Type = Article
\bibitem[{Elkins-Tanton(2008)}]{Elkins-Tanton2008}
\bibinfo{author}{Elkins-Tanton, L.T.}, \bibinfo{year}{2008}.
\newblock \bibinfo{title}{{Linked magma ocean solidification and atmospheric
  growth for Earth and Mars}}.
\newblock \bibinfo{journal}{Earth and Planetary Science Letters}
  \bibinfo{volume}{271}, \bibinfo{pages}{181--191}.
\newblock \DOIprefix\doi{10.1016/j.epsl.2008.03.062}.
%Type = Article
\bibitem[{Funamori and Sato(2010)}]{Funamori2010}
\bibinfo{author}{Funamori, N.}, \bibinfo{author}{Sato, T.},
  \bibinfo{year}{2010}.
\newblock \bibinfo{title}{{Density contrast between silicate melts and crystals
  in the deep mantle: An integrated view based on static-compression data}}.
\newblock \bibinfo{journal}{Earth and Planetary Science Letters}
  \bibinfo{volume}{295}, \bibinfo{pages}{435--440}.
\newblock \URLprefix \url{http://dx.doi.org/10.1016/j.epsl.2010.04.021},
  \DOIprefix\doi{10.1016/j.epsl.2010.04.021}.
%Type = Article
\bibitem[{Gardner et~al.(1999)Gardner, Hilton and Carroll}]{Gardner1999}
\bibinfo{author}{Gardner, J.E.}, \bibinfo{author}{Hilton, M.},
  \bibinfo{author}{Carroll, M.R.}, \bibinfo{year}{1999}.
\newblock \bibinfo{title}{{Experimental constraints on degassing of magma:
  Isothermal bubble growth during continuous decompression from high
  pressure}}.
\newblock \bibinfo{journal}{Earth and Planetary Science Letters}
  \bibinfo{volume}{168}, \bibinfo{pages}{201--218}.
\newblock \DOIprefix\doi{10.1016/S0012-821X(99)00051-5}.
%Type = Article
\bibitem[{Gerya et~al.(2008)Gerya, Connolly and Yuen}]{Gerya2008}
\bibinfo{author}{Gerya, T.V.}, \bibinfo{author}{Connolly, J.A.},
  \bibinfo{author}{Yuen, D.A.}, \bibinfo{year}{2008}.
\newblock \bibinfo{title}{{Why is terrestrial subduction one-sided?}}
\newblock \bibinfo{journal}{Geology} \bibinfo{volume}{36},
  \bibinfo{pages}{43--46}.
\newblock \DOIprefix\doi{10.1130/G24060A.1}.
%Type = Article
\bibitem[{Hamano et~al.(2013)Hamano, Abe and Genda}]{Hamano2013}
\bibinfo{author}{Hamano, K.}, \bibinfo{author}{Abe, Y.},
  \bibinfo{author}{Genda, H.}, \bibinfo{year}{2013}.
\newblock \bibinfo{title}{{Emergence of two types of terrestrial planet on
  solidification of magma ocean}}.
\newblock \bibinfo{journal}{Nature} \bibinfo{volume}{497},
  \bibinfo{pages}{607--610}.
\newblock \URLprefix \url{http://dx.doi.org/10.1038/nature12163},
  \DOIprefix\doi{10.1038/nature12163}.
%Type = Article
\bibitem[{Hier-Majumder and Hirschmann(2017)}]{Hier-Majumder2017}
\bibinfo{author}{Hier-Majumder, S.}, \bibinfo{author}{Hirschmann, M.M.},
  \bibinfo{year}{2017}.
\newblock \bibinfo{title}{{The origin of volatiles in the Earth's mantle}}.
\newblock \bibinfo{journal}{Geochemistry, Geophysics, Geosystems}
  \bibinfo{volume}{18}, \bibinfo{pages}{3078--3092}.
\newblock \DOIprefix\doi{10.1002/2017GC006937}.
%Type = Article
\bibitem[{Kodama et~al.(2019)Kodama, Genda, O'ishi, Abe-Ouchi and
  Abe}]{Kodama2019}
\bibinfo{author}{Kodama, T.}, \bibinfo{author}{Genda, H.},
  \bibinfo{author}{O'ishi, R.}, \bibinfo{author}{Abe-Ouchi, A.},
  \bibinfo{author}{Abe, Y.}, \bibinfo{year}{2019}.
\newblock \bibinfo{title}{{Inner edge of habitable aones for Earth-sized
  planets with various surface water distributions}}.
\newblock \bibinfo{journal}{Journal of Geophysical Research: Planets}
  \bibinfo{volume}{124}, \bibinfo{pages}{2306--2324}.
\newblock \DOIprefix\doi{10.1029/2019JE006037},
  \href{http://arxiv.org/abs/1908.05909}{\tt arXiv:1908.05909}.
%Type = Article
\bibitem[{Kopparapu et~al.(2013)Kopparapu, Ramirez, Kasting, Eymet, Robinson,
  Mahadevan, Terrien, Domagal-Goldman, Meadows and Deshpande}]{Kopparapu2013}
\bibinfo{author}{Kopparapu, R.K.}, \bibinfo{author}{Ramirez, R.},
  \bibinfo{author}{Kasting, J.F.}, \bibinfo{author}{Eymet, V.},
  \bibinfo{author}{Robinson, T.D.}, \bibinfo{author}{Mahadevan, S.},
  \bibinfo{author}{Terrien, R.C.}, \bibinfo{author}{Domagal-Goldman, S.},
  \bibinfo{author}{Meadows, V.}, \bibinfo{author}{Deshpande, R.},
  \bibinfo{year}{2013}.
\newblock \bibinfo{title}{{Habitable zones around main-sequence stars: New
  estimates}}.
\newblock \bibinfo{journal}{Astrophysical Journal} \bibinfo{volume}{765},
  \bibinfo{pages}{131}.
\newblock \DOIprefix\doi{10.1088/0004-637X/765/2/131},
  \href{http://arxiv.org/abs/1301.6674}{\tt arXiv:1301.6674}.
%Type = Article
\bibitem[{Korenaga(2007)}]{Korenaga2007}
\bibinfo{author}{Korenaga, J.}, \bibinfo{year}{2007}.
\newblock \bibinfo{title}{{Thermal cracking and the deep hydration of oceanic
  lithosphere : A key to the generation of plate tectonics?}}
\newblock \bibinfo{journal}{Journal of Geophysical Research}
  \bibinfo{volume}{112}, \bibinfo{pages}{B05408}.
\newblock \DOIprefix\doi{10.1029/2006JB004502}.
%Type = Article
\bibitem[{Korenaga(2018)}]{Korenaga2018b}
\bibinfo{author}{Korenaga, J.}, \bibinfo{year}{2018}.
\newblock \bibinfo{title}{{Crustal evolution and mantle dynamics through Earth
  history}}.
\newblock \bibinfo{journal}{Philosophical Transactions of the Royal Society A}
  \bibinfo{volume}{376}, \bibinfo{pages}{20170408}.
\newblock \DOIprefix\doi{10.1098/rsta.2017.0408}.
%Type = Article
\bibitem[{Korenaga(2025)}]{Korenaga2025d}
\bibinfo{author}{Korenaga, J.}, \bibinfo{year}{2025}.
\newblock \bibinfo{title}{{Tidal dissipation within Earth's solidifying magma
  ocean: III. Effects of matrix compaction}}.
\newblock \bibinfo{journal}{Icarus} \bibinfo{volume}{442},
  \bibinfo{pages}{116759}.
\newblock \URLprefix \url{https://doi.org/10.1016/j.icarus.2025.116759},
  \DOIprefix\doi{10.1016/j.icarus.2025.116759}.
%Type = Article
\bibitem[{Labrosse et~al.(2007)Labrosse, Hernlund and Coltice}]{Labrosse2007}
\bibinfo{author}{Labrosse, S.}, \bibinfo{author}{Hernlund, J.W.},
  \bibinfo{author}{Coltice, N.}, \bibinfo{year}{2007}.
\newblock \bibinfo{title}{{A crystallizing dense magma ocean at the base of the
  Earth's mantle}}.
\newblock \bibinfo{journal}{Nature} \bibinfo{volume}{450},
  \bibinfo{pages}{866--869}.
\newblock \DOIprefix\doi{10.1038/nature06355}.
%Type = Article
\bibitem[{Lichtenberg et~al.(2021)Lichtenberg, Bower, Hammond, Boukrouche,
  Sanan, Tsai and Pierrehumbert}]{Lichtenberg2021a}
\bibinfo{author}{Lichtenberg, T.}, \bibinfo{author}{Bower, D.J.},
  \bibinfo{author}{Hammond, M.}, \bibinfo{author}{Boukrouche, R.},
  \bibinfo{author}{Sanan, P.}, \bibinfo{author}{Tsai, S.M.},
  \bibinfo{author}{Pierrehumbert, R.T.}, \bibinfo{year}{2021}.
\newblock \bibinfo{title}{{Vertically resolved magma
  ocean^^e2^^80^^93protoatmosphere evolution: H$_2$, H$_2$O, CO$_2$, CH$_4$,
  CO, O$_2$, and N$_2$ as Primary Absorbers}}.
\newblock \bibinfo{journal}{Journal of Geophysical Research: Planets}
  \bibinfo{volume}{126}, \bibinfo{pages}{e2020JE006711}.
\newblock \DOIprefix\doi{10.1029/2020JE006711}.
%Type = Article
\bibitem[{Lichtenberg et~al.(2026)Lichtenberg, Schaefer, Krissansen-Totton,
  Miguel, Sergeev, Baumeister, Cmiel, Janssen, Nguyen, Miyazaki, Nicholls,
  Papesh, Pelissard, Peng, Perez, Postolec, Sastre, Salvador, Spreeuw, Zorzi,
  Fauchez, Hamano, Leconte, Maurice, Noack and Soucasse}]{Lichtenberg2026}
\bibinfo{author}{Lichtenberg, T.}, \bibinfo{author}{Schaefer, L.},
  \bibinfo{author}{Krissansen-Totton, J.}, \bibinfo{author}{Miguel, Y.},
  \bibinfo{author}{Sergeev, D.E.}, \bibinfo{author}{Baumeister, P.},
  \bibinfo{author}{Cmiel, J.}, \bibinfo{author}{Janssen, L.J.},
  \bibinfo{author}{Nguyen, T.G.}, \bibinfo{author}{Miyazaki, Y.},
  \bibinfo{author}{Nicholls, H.}, \bibinfo{author}{Papesh, A.},
  \bibinfo{author}{Pelissard, H.}, \bibinfo{author}{Peng, B.},
  \bibinfo{author}{Perez, J.}, \bibinfo{author}{Postolec, E.},
  \bibinfo{author}{Sastre, M.}, \bibinfo{author}{Salvador, A.},
  \bibinfo{author}{Spreeuw, H.}, \bibinfo{author}{Zorzi, A.},
  \bibinfo{author}{Fauchez, T.J.}, \bibinfo{author}{Hamano, K.},
  \bibinfo{author}{Leconte, J.}, \bibinfo{author}{Maurice, M.},
  \bibinfo{author}{Noack, L.}, \bibinfo{author}{Soucasse, L.},
  \bibinfo{year}{2026}.
\newblock \bibinfo{title}{{Coupled atmospHere Interior modeL Intercomparison
  (CHILI)―Protocol Version 1.0: A CUISINES intercomparison project of magma
  ocean models}}.
\newblock \bibinfo{journal}{Planetary Science Journal} \bibinfo{volume}{7},
  \bibinfo{pages}{108}.
\newblock \URLprefix \url{http://dx.doi.org/10.3847/PSJ/ae593b},
  \DOIprefix\doi{10.3847/PSJ/ae593b}.
%Type = Article
\bibitem[{Lu et~al.(2025)Lu, Yang, Long, Xian, Li and Du}]{Lu2025}
\bibinfo{author}{Lu, W.}, \bibinfo{author}{Yang, Y.N.}, \bibinfo{author}{Long,
  T.}, \bibinfo{author}{Xian, H.}, \bibinfo{author}{Li, Y.},
  \bibinfo{author}{Du, Z.}, \bibinfo{year}{2025}.
\newblock \bibinfo{title}{{Substantial water retained early in Earth's deep
  mantle}}.
\newblock \bibinfo{journal}{Science} \bibinfo{volume}{390},
  \bibinfo{pages}{1177--1180}.
\newblock \DOIprefix\doi{10.1126/science.adx5883}.
%Type = Article
\bibitem[{McKenzie(2011)}]{McKenzie2011}
\bibinfo{author}{McKenzie, D.}, \bibinfo{year}{2011}.
\newblock \bibinfo{title}{{Compaction and crystallization in magma chambers:
  Towards a model of the Skaergaard intrusion}}.
\newblock \bibinfo{journal}{Journal of Petrology} \bibinfo{volume}{52},
  \bibinfo{pages}{905--930}.
\newblock \DOIprefix\doi{10.1093/petrology/egr009}.
%Type = Article
\bibitem[{Mei et~al.(2002)Mei, Bai, Hiraga and Kohlstedt}]{Mei2002}
\bibinfo{author}{Mei, S.}, \bibinfo{author}{Bai, W.}, \bibinfo{author}{Hiraga,
  T.}, \bibinfo{author}{Kohlstedt, D.L.}, \bibinfo{year}{2002}.
\newblock \bibinfo{title}{{Influence of melt on the creep behavior of
  olivine-basalt aggregates under hydrous conditions}}.
\newblock \bibinfo{journal}{Earth and Planetary Science Letters}
  \bibinfo{volume}{201}, \bibinfo{pages}{491--507}.
\newblock \DOIprefix\doi{10.1016/S0012-821X(02)00745-8}.
%Type = Article
\bibitem[{Miyazaki and Korenaga(2019a)}]{Miyazaki2019a}
\bibinfo{author}{Miyazaki, Y.}, \bibinfo{author}{Korenaga, J.},
  \bibinfo{year}{2019}a.
\newblock \bibinfo{title}{{On the timescale of magma ocean solidification and
  its chemical consequences: 1. Thermodynamic database for liquid at high
  pressures}}.
\newblock \bibinfo{journal}{Journal of Geophysical Research: Solid Earth}
  \bibinfo{volume}{124}, \bibinfo{pages}{3382--3398}.
\newblock \DOIprefix\doi{10.1029/2018JB016932}.
%Type = Article
\bibitem[{Miyazaki and Korenaga(2019b)}]{Miyazaki2019b}
\bibinfo{author}{Miyazaki, Y.}, \bibinfo{author}{Korenaga, J.},
  \bibinfo{year}{2019}b.
\newblock \bibinfo{title}{{On the timescale of magma ocean solidification and
  its chemical consequences: 2. Compositional differentiation under crystal
  accumulation and matrix compaction}}.
\newblock \bibinfo{journal}{Journal of Geophysical Research: Solid Earth}
  \bibinfo{volume}{124}, \bibinfo{pages}{3399--3419}.
\newblock \DOIprefix\doi{10.1029/2018JB016928}.
%Type = Article
\bibitem[{Miyazaki and Korenaga(2022)}]{Miyazaki2022b}
\bibinfo{author}{Miyazaki, Y.}, \bibinfo{author}{Korenaga, J.},
  \bibinfo{year}{2022}.
\newblock \bibinfo{title}{{Inefficient water degassing inhibits ocean formation
  on rocky planets: An insight from self-consistent mantle degassing models}}.
\newblock \bibinfo{journal}{Astrobiology} \bibinfo{volume}{22},
  \bibinfo{pages}{713--734}.
\newblock \DOIprefix\doi{10.1089/ast.2021.0126}.
%Type = Article
\bibitem[{Molli{\`{e}}re et~al.(2019)Molli{\`{e}}re, Wardenier, van Boekel,
  Henning, Molaverdikhani and Snellen}]{Molliere2019}
\bibinfo{author}{Molli{\`{e}}re, P.}, \bibinfo{author}{Wardenier, J.P.},
  \bibinfo{author}{van Boekel, R.}, \bibinfo{author}{Henning, T.},
  \bibinfo{author}{Molaverdikhani, K.}, \bibinfo{author}{Snellen, I.A.G.},
  \bibinfo{year}{2019}.
\newblock \bibinfo{title}{{petitRADTRANS}}.
\newblock \bibinfo{journal}{Astronomy and Astrophysics Astrophysics}
  \bibinfo{volume}{627}, \bibinfo{pages}{A67}.
\newblock \DOIprefix\doi{10.1051/0004-6361/201935470}.
%Type = Article
\bibitem[{Morbidelli et~al.(2000)Morbidelli, Chambers, Lunine, Petit, Robert,
  Valsecchi and Cyr}]{Morbidelli2000}
\bibinfo{author}{Morbidelli, A.}, \bibinfo{author}{Chambers, J.E.},
  \bibinfo{author}{Lunine, J.I.}, \bibinfo{author}{Petit, J.M.},
  \bibinfo{author}{Robert, F.}, \bibinfo{author}{Valsecchi, G.B.},
  \bibinfo{author}{Cyr, K.E.}, \bibinfo{year}{2000}.
\newblock \bibinfo{title}{{Source regions and timescales for the delivery of
  water to the Earth}}.
\newblock \bibinfo{journal}{Meteoritics and Planetary Science}
  \bibinfo{volume}{35}, \bibinfo{pages}{1309--1320}.
\newblock \DOIprefix\doi{10.1111/j.1945-5100.2000.tb01518.x}.
%Type = Article
\bibitem[{Mosenfelder et~al.(2009)Mosenfelder, Asimow, Frost, Rubie and
  Ahrens}]{Mosenfelder2009}
\bibinfo{author}{Mosenfelder, J.L.}, \bibinfo{author}{Asimow, P.D.},
  \bibinfo{author}{Frost, D.J.}, \bibinfo{author}{Rubie, D.C.},
  \bibinfo{author}{Ahrens, T.J.}, \bibinfo{year}{2009}.
\newblock \bibinfo{title}{{The MgSiO$_3$ system at high pressure: Thermodynamic
  properties of perovskite, postperovskite, and melt from global inversion of
  shock and static compression data}}.
\newblock \bibinfo{journal}{Journal of Geophysical Research}
  \bibinfo{volume}{114}, \bibinfo{pages}{B01203}.
\newblock \DOIprefix\doi{10.1029/2008JB005900}.
%Type = Article
\bibitem[{Mukhopadhyay and Parai(2019)}]{Mukhopadhyay2019}
\bibinfo{author}{Mukhopadhyay, S.}, \bibinfo{author}{Parai, R.},
  \bibinfo{year}{2019}.
\newblock \bibinfo{title}{{Noble gases: A record of Earth's evolution and
  mantle dynamics}}.
\newblock \bibinfo{journal}{Annual Review of Earth and Planetary Sciences}
  \bibinfo{volume}{47}, \bibinfo{pages}{389--419}.
\newblock \DOIprefix\doi{10.1146/annurev-earth-053018-060238}.
%Type = Article
\bibitem[{Nakajima et~al.(1992)Nakajima, Hayashi and Abe}]{Nakajima1992}
\bibinfo{author}{Nakajima, S.}, \bibinfo{author}{Hayashi, Y.Y.},
  \bibinfo{author}{Abe, Y.}, \bibinfo{year}{1992}.
\newblock \bibinfo{title}{{A study on the ``runaway greenhouse effect'' with a
  one-dimensional radiative-convective equilibrium model}}.
\newblock \bibinfo{journal}{Journal of the Atmospheric Sciences}
  \bibinfo{volume}{49}, \bibinfo{pages}{2256--2266}.
\newblock \DOIprefix\doi{10.1175/1520-0469(1992)049<2256:ASOTGE>2.0.CO;2}.
%Type = Article
\bibitem[{Nicholls et~al.(2026)Nicholls, Krissansen-Totton, Lichtenberg,
  Schaefer, Hamano, Maurice, Samuel, Papesh, Ortiz-Quintana, Perez, Miguel,
  Sergeev, Baumeister, Dash, Janssen, Keathley, de~Larminat, Marcq, Noack,
  Pelissard, Peng, Postolec, Ramirez, Sastre and Zorzi}]{Nicholls2026}
\bibinfo{author}{Nicholls, H.}, \bibinfo{author}{Krissansen-Totton, J.},
  \bibinfo{author}{Lichtenberg, T.}, \bibinfo{author}{Schaefer, L.},
  \bibinfo{author}{Hamano, K.}, \bibinfo{author}{Maurice, M.},
  \bibinfo{author}{Samuel, H.}, \bibinfo{author}{Papesh, A.},
  \bibinfo{author}{Ortiz-Quintana, C.}, \bibinfo{author}{Perez, J.},
  \bibinfo{author}{Miguel, Y.}, \bibinfo{author}{Sergeev, D.},
  \bibinfo{author}{Baumeister, P.}, \bibinfo{author}{Dash, S.},
  \bibinfo{author}{Janssen, L.}, \bibinfo{author}{Keathley, J.},
  \bibinfo{author}{de~Larminat, A.}, \bibinfo{author}{Marcq, E.},
  \bibinfo{author}{Noack, L.}, \bibinfo{author}{Pelissard, H.},
  \bibinfo{author}{Peng, B.}, \bibinfo{author}{Postolec, E.},
  \bibinfo{author}{Ramirez, R.}, \bibinfo{author}{Sastre, M.},
  \bibinfo{author}{Zorzi, A.}, \bibinfo{year}{2026}.
\newblock \bibinfo{title}{{Coupled atmospHere Interior modeL Intercomparison
  (CHILI). I. Evolutionary Modelling -- Primordial magma oceans of Earth and
  Venus}} , \bibinfo{pages}{2606.24757}\URLprefix
  \url{http://arxiv.org/abs/2606.24757},
  \href{http://arxiv.org/abs/2606.24757}{\tt arXiv:2606.24757}.
%Type = Article
\bibitem[{Nimmo and Mukhopadhyay(2026)}]{Nimmo2026}
\bibinfo{author}{Nimmo, F.}, \bibinfo{author}{Mukhopadhyay, S.},
  \bibinfo{year}{2026}.
\newblock \bibinfo{title}{{Tungsten and xenon isotopic constraints on the
  timing of Moon formation and early Earth degassing}}.
\newblock \bibinfo{journal}{Earth and Planetary Science Letters}
  \bibinfo{volume}{688}, \bibinfo{pages}{120086}.
%Type = Article
\bibitem[{Nomura et~al.(2011)Nomura, Ozawa, Tateno, Hirose, Hernlund, Muto,
  Ishii and Hiraoka}]{Nomura2011}
\bibinfo{author}{Nomura, R.}, \bibinfo{author}{Ozawa, H.},
  \bibinfo{author}{Tateno, S.}, \bibinfo{author}{Hirose, K.},
  \bibinfo{author}{Hernlund, J.}, \bibinfo{author}{Muto, S.},
  \bibinfo{author}{Ishii, H.}, \bibinfo{author}{Hiraoka, N.},
  \bibinfo{year}{2011}.
\newblock \bibinfo{title}{{Spin crossover and iron-rich silicate melt in the
  Earth's deep mantle}}.
\newblock \bibinfo{journal}{Nature} \bibinfo{volume}{473},
  \bibinfo{pages}{199--202}.
\newblock \URLprefix \url{http://dx.doi.org/10.1038/nature09940},
  \DOIprefix\doi{10.1038/nature09940}.
%Type = Article
\bibitem[{O'Brien et~al.(2018)O'Brien, Izidoro, Jacobson, Raymond and
  Rubie}]{OBrien2018}
\bibinfo{author}{O'Brien, D.P.}, \bibinfo{author}{Izidoro, A.},
  \bibinfo{author}{Jacobson, S.A.}, \bibinfo{author}{Raymond, S.N.},
  \bibinfo{author}{Rubie, D.C.}, \bibinfo{year}{2018}.
\newblock \bibinfo{title}{{The delivery of water during terrestrial planet
  formation}}.
\newblock \bibinfo{journal}{Space Science Reviews} \bibinfo{volume}{214},
  \bibinfo{pages}{47}.
\newblock \URLprefix \url{http://dx.doi.org/10.1007/s11214-018-0475-8},
  \DOIprefix\doi{10.1007/s11214-018-0475-8},
  \href{http://arxiv.org/abs/1801.05456}{\tt arXiv:1801.05456}.
%Type = Article
\bibitem[{Papale(1997)}]{Papale1997}
\bibinfo{author}{Papale, P.}, \bibinfo{year}{1997}.
\newblock \bibinfo{title}{{Modeling of the solubility of a one-component H$_2$O
  or CO$_2$ fluid in silicate liquids}}.
\newblock \bibinfo{journal}{Contributions to Mineralogy and Petrology}
  \bibinfo{volume}{126}, \bibinfo{pages}{237--251}.
\newblock \DOIprefix\doi{10.1007/s004100050247}.
%Type = Article
\bibitem[{Quintana et~al.(2016)Quintana, Barclay, Borucki, Rowe and
  Chambers}]{Quintana2016}
\bibinfo{author}{Quintana, E.V.}, \bibinfo{author}{Barclay, T.},
  \bibinfo{author}{Borucki, W.J.}, \bibinfo{author}{Rowe, J.F.},
  \bibinfo{author}{Chambers, J.E.}, \bibinfo{year}{2016}.
\newblock \bibinfo{title}{{The frequency of giant impacts on Earth-like
  worlds}}.
\newblock \bibinfo{journal}{The Astrophysical Journal} \bibinfo{volume}{821},
  \bibinfo{pages}{126}.
\newblock \URLprefix \url{http://dx.doi.org/10.3847/0004-637X/821/2/126},
  \DOIprefix\doi{10.3847/0004-637x/821/2/126},
  \href{http://arxiv.org/abs/1511.03663}{\tt arXiv:1511.03663}.
%Type = Article
\bibitem[{Salvador et~al.(2017)Salvador, Massol, Davaille, Marcq, Sarda and
  Chassefi{\`{e}}re}]{Salvador2017}
\bibinfo{author}{Salvador, A.}, \bibinfo{author}{Massol, H.},
  \bibinfo{author}{Davaille, A.}, \bibinfo{author}{Marcq, E.},
  \bibinfo{author}{Sarda, P.}, \bibinfo{author}{Chassefi{\`{e}}re, E.},
  \bibinfo{year}{2017}.
\newblock \bibinfo{title}{{The relative influence of H$_2$O and CO$_2$ on the
  primitive surface conditions and evolution of rocky planets}}.
\newblock \bibinfo{journal}{Journal of Geophysical Research: Planets}
  \bibinfo{volume}{122}, \bibinfo{pages}{1458--1486}.
\newblock \DOIprefix\doi{10.1002/2017JE005286}.
%Type = Article
\bibitem[{Salvador and Samuel(2023)}]{Salvador2023a}
\bibinfo{author}{Salvador, A.}, \bibinfo{author}{Samuel, H.},
  \bibinfo{year}{2023}.
\newblock \bibinfo{title}{{Convective outgassing efficiency in planetary magma
  oceans: Insights from computational fluid dynamics}}.
\newblock \bibinfo{journal}{Icarus} \bibinfo{volume}{390},
  \bibinfo{pages}{115265}.
\newblock \URLprefix \url{https://doi.org/10.1016/j.icarus.2022.115265},
  \DOIprefix\doi{10.1016/j.icarus.2022.115265},
  \href{http://arxiv.org/abs/2209.06199}{\tt arXiv:2209.06199}.
%Type = Article
\bibitem[{Sasaki and Nakazawa(1986)}]{Sasaki1986}
\bibinfo{author}{Sasaki, S.}, \bibinfo{author}{Nakazawa, K.},
  \bibinfo{year}{1986}.
\newblock \bibinfo{title}{{Metal‐silicate fractionation in the growing Earth:
  Energy source for the terrestrial magma ocean}}.
\newblock \bibinfo{journal}{Journal of Geophysical Research}
  \bibinfo{volume}{91}, \bibinfo{pages}{9231--9238}.
\newblock \DOIprefix\doi{10.1029/jb091ib09p09231}.
%Type = Article
\bibitem[{Sim et~al.(2024)Sim, Hirschmann and Hier-Majumder}]{Sim2024}
\bibinfo{author}{Sim, S.J.}, \bibinfo{author}{Hirschmann, M.M.},
  \bibinfo{author}{Hier-Majumder, S.}, \bibinfo{year}{2024}.
\newblock \bibinfo{title}{{Volatile and trace element storage in a
  crystallizing Martian magma ocean}}.
\newblock \bibinfo{journal}{Journal of Geophysical Research: Planets}
  \bibinfo{volume}{129}, \bibinfo{pages}{e2024JE008346}.
\newblock \DOIprefix\doi{10.1029/2024JE008346}.
%Type = Incollection
\bibitem[{Solomatov(2015)}]{Solomatov2015}
\bibinfo{author}{Solomatov, V.S.}, \bibinfo{year}{2015}.
\newblock \bibinfo{title}{{Magma oceans and primordial mantle
  differentiation}}, in: \bibinfo{editor}{Schubert, G.} (Ed.),
  \bibinfo{booktitle}{Treatise on Geophysics, Second Edition}.
  \bibinfo{publisher}{Elsevier}. volume~\bibinfo{volume}{9}, pp.
  \bibinfo{pages}{81--104}.
\newblock \URLprefix
  \url{http://dx.doi.org/10.1016/B978-0-444-53802-4.00155-X},
  \DOIprefix\doi{10.1016/B978-044452748-6.00141-3}.
%Type = Article
\bibitem[{Solomatov and Stevenson(1993)}]{Solomatov1993c}
\bibinfo{author}{Solomatov, V.S.}, \bibinfo{author}{Stevenson, D.J.},
  \bibinfo{year}{1993}.
\newblock \bibinfo{title}{{Kinetics of crystal growth in a terrestrial magma
  ocean}}.
\newblock \bibinfo{journal}{Journal of Geophysical Research}
  \bibinfo{volume}{98}, \bibinfo{pages}{5407--5418}.
%Type = Article
\bibitem[{Stixrude and Lithgow-Bertelloni(2011)}]{Stixrude2011}
\bibinfo{author}{Stixrude, L.}, \bibinfo{author}{Lithgow-Bertelloni, C.},
  \bibinfo{year}{2011}.
\newblock \bibinfo{title}{{Thermodynamics of mantle minerals - II. Phase
  equilibria}}.
\newblock \bibinfo{journal}{Geophysical Journal International}
  \bibinfo{volume}{184}, \bibinfo{pages}{1180--1213}.
\newblock \DOIprefix\doi{10.1111/j.1365-246X.2010.04890.x}.
%Type = Article
\bibitem[{Stolper et~al.(1981)Stolper, Walker, Hager and Hays}]{Stolper1981}
\bibinfo{author}{Stolper, E.}, \bibinfo{author}{Walker, D.},
  \bibinfo{author}{Hager, B.H.}, \bibinfo{author}{Hays, J.F.},
  \bibinfo{year}{1981}.
\newblock \bibinfo{title}{{Melt segregation from partially molten source
  regions: The importance of melt density and source region size}}.
\newblock \bibinfo{journal}{Journal of Geophysical Research}
  \bibinfo{volume}{86}, \bibinfo{pages}{6261--6271}.
%Type = Article
\bibitem[{Thames and Foley(2026)}]{Thames2026}
\bibinfo{author}{Thames, A.B.}, \bibinfo{author}{Foley, B.J.},
  \bibinfo{year}{2026}.
\newblock \bibinfo{title}{{Reconciling coupled thermal-water evolution models
  of Earth with observations through variable regassing efficiency}}.
\newblock \bibinfo{journal}{Journal of Geophysical Research: Solid Earth}
  \bibinfo{volume}{131}, \bibinfo{pages}{e2025JB033701}.
\newblock \DOIprefix\doi{10.1029/2025JB033701}.
%Type = Book
\bibitem[{Turcotte and Schubert(2002)}]{Turcotte2002}
\bibinfo{author}{Turcotte, D.L.}, \bibinfo{author}{Schubert, G.},
  \bibinfo{year}{2002}.
\newblock \bibinfo{title}{{Geodynamics}}.
\newblock \bibinfo{edition}{2} ed., \bibinfo{publisher}{Cambridge University
  Press}, \bibinfo{address}{New York, NY}.
%Type = Article
\bibitem[{Wagner et~al.(2019)Wagner, Plesa and Rozel}]{Wagner2019}
\bibinfo{author}{Wagner, F.W.}, \bibinfo{author}{Plesa, A.C.},
  \bibinfo{author}{Rozel, A.B.}, \bibinfo{year}{2019}.
\newblock \bibinfo{title}{{Calibrating mixing-length theory for thermal
  convection in rocky planets}}.
\newblock \bibinfo{journal}{Geophysical Journal International}
  \bibinfo{volume}{217}, \bibinfo{pages}{75--89}.
\newblock \DOIprefix\doi{10.1093/gji/ggy543}.

\end{thebibliography}
\end{document}